\documentclass[article]{aastex631}
\usepackage{graphicx} 
\usepackage{amsfonts} 
\usepackage[version=4]{mhchem}
\usepackage{amssymb}
\usepackage{lipsum}
\usepackage{wrapfig}
\usepackage{amsmath}
\usepackage[T1]{fontenc}
\usepackage{subfigure}

\usepackage{hhline}
\usepackage{multirow}

\begin{document}


\title{How Does Radiative Cooling Modify Jet Efficiency in Magnetically Arrested Disks?}

\correspondingauthor{Akshay Singh}
\email{akshay.singh@biu.ac.il}

\author[0009-0006-7515-5164]{Akshay Singh}
\affiliation{Bar-Ilan University, Ramat-Gan 5290002, Israel. \\}

\author[0000-0003-4477-1846]{Damien B\'egu\'e }
\affiliation{Bar-Ilan University, Ramat-Gan 5290002, Israel. \\}


\author[0000-0001-8667-0889]{Asaf Pe'er}
\affiliation{Bar-Ilan University, Ramat-Gan 5290002, Israel. \\}

\begin{abstract}
The efficiency of relativistic jets from magnetically arrested disks (MADs) depends strongly on black hole (BH) spin, as the Blandford–Znajek mechanism relies on the magnetic flux accumulated near the BH event horizon. However, the impact of mass accretion rate and radiative cooling on the spin dependence of jet efficiency remains an open question. We investigate the dependence of jet efficiency over a range of BH spins ($a_*= -0.94,0,0.94$) and mass accretion rates ($10^{-7}$--$10^{-4}\dot{M}_{\mathrm{Edd}}$) using a suite of general relativistic magnetohydrodynamic simulations of radiatively cooled MADs. We find that the response to increasing accretion rate is strongly spin-dependent. For a non-spinning BH, the jet efficiency remains negligible across the explored accretion rates. For retrograde spin ($a_*=- 0.94$), the initially $\sim 20\%$ efficiency decreases with increasing accretion rate, approaching nearly zero at $10^{-4}\dot{M}_{\mathrm{Edd}}$.
The rapidly spinning prograde case ($a_*=0.94$), however, exhibits a striking evolution: the efficiency decreases from $\sim100\%$ at $10^{-7}\dot{M}_{\mathrm{Edd}}$, to $\sim40\%$ at $10^{-6}\dot{M}_{\mathrm{Edd}}$ and approaches zero as the accretion rate increases further. We trace this suppression to a reduction in the magnetic contribution to the radial energy flux, associated with a decrease in the gas angular velocity. We further demonstrate analytically that, when the rotational motion is suppressed and the toroidal magnetic field becomes highly subdominant to the radial component, the outgoing Poynting flux asymptotically vanishes. Our results identify a potential mechanism through which radiative cooling can suppress spin-powered jets, offering a possible physical connection to the observed quenching of compact jets during hard-to-soft state transitions in BH X-ray binaries.
\end{abstract}


\section{Introduction} \label{sec:intro}

Relativistic jets are among the most energetic phenomena associated with accreting black holes (BHs) \citep[e.g.,][]{BBR84}. They are observed in a wide range of astrophysical systems, including X-ray binaries (XRBs) and active galactic nuclei (AGN), where they transport energy and angular momentum from the vicinity of the central object to much larger distances \citep{Mirable+99,Meier+01,Fender2004,Blandford+19}. Despite their importance, the physical conditions that determine the power of these outflows and their dependence on the properties of the accretion flow are not yet fully understood. In particular, the connection between BH spin, magnetic-field configuration, and the thermodynamic state of the accreting gas plays a central role in determining the efficiency of jet production \citep{Tchekho+12,Mckinney+12,Avara+16, Ricarte+23,curd+23,GQZ+23}. 

For a rotating BH, one of the leading mechanisms for launching relativistic jets is the Blandford--Znajek (BZ) process \citep{BZ+77}. In this mechanism, large-scale magnetic field lines threading the BH event horizon extract rotational energy from the BH through electromagnetic stresses, producing an outward-directed Poynting flux. To leading order, the BZ power scales as
$P_{\rm BZ} \propto \Phi_{\rm BH}^{2}\Omega_{\rm H}^{2}$,
where $\Phi_{\rm BH}$ is the magnetic flux threading the event horizon and $\Omega_{\rm H}$ is the angular velocity of the BH horizon \citep{Tchekho+11,Tchekho+12,Tchekho+12b}. The horizon angular velocity is given by $\Omega_{\rm H} = a_* c/2r_{\rm H}$, where $r_{\rm H} = r_{\rm g}(1+\sqrt{1-a_*^2})$.
Here, $a_*$ is the dimensionless BH spin and $r_{\rm g}=GM/c^2$ is the gravitational radius. This relation highlights the importance of BH spin in determining the available electromagnetic power. Indeed, general relativistic magnetohydrodynamic (GRMHD) simulations have demonstrated that rapidly spinning BHs can produce efficient jets, with efficiencies exceeding $100\%$ of the accreted rest-mass energy. Such efficiencies indicate that energy is extracted from the rotational energy reservoir of the BH rather than being supplied entirely by the accreting matter \citep{Tchekho+11,Narayan+22}.

The magnetic flux accumulated near the BH is therefore as important as BH spin in determining the resulting jet power. When a large-scale poloidal magnetic field is transported inward by the accreting gas or generated within the disk, its accumulated magnetic pressure can become comparable to the ram pressure of the inflow. The resulting configuration is known as a magnetically arrested disk (MAD; \citealp{Kogan+74,Kogan+76,Narayan+003,Igu+08,Begelman+22}).  In this state, magnetic forces become dynamically dominant in the innermost accretion flow, significantly influencing the accretion dynamics and restricting the continuous inward motion of the gas. Accretion nevertheless proceeds through the accumulated magnetic field via non-axisymmetric interchange motions, in which denser gas penetrates the magnetically dominated regions in the form of streams or filaments, while magnetic flux is displaced outward \citep{Lubow+94,Lubow+95, Ripperda+22, Chatterjee+22}.
MADs therefore provide favorable conditions for the production of powerful BZ jets, whose power is enhanced by the large magnetic flux threading the BH horizon.

While the role of BH spin and magnetic flux in determining jet power is well established, the influence of increasing mass accretion rates and the associated radiative cooling on this relationship remains less explored. 
Most GRMHD studies of accretion flows have focused on radiatively inefficient systems, in which radiative processes are neglected and the energy dissipated within the accretion flow is largely retained by the gas and advected inward toward the BH.
However, radiative losses can become dynamically important as the mass accretion rate increases. Cooling modifies the thermal energy and pressure of the gas and can consequently alter the disk thickness, density distribution, and magnetic-field structure. These changes are particularly relevant in MADs, where magnetic stresses play a major role in regulating the accretion dynamics. Previous radiative GRMHD studies have demonstrated that radiative losses can modify the structure and emission properties of BH accretion flows, as well as the relative importance of radiation and magnetic outflows \citep{Dibi+12,Avara+16, Yoon+20, dihingia+23,Singh25,Ming+26,Long+26}. Nevertheless, the combined influence of radiative cooling and BH spin on the electromagnetic energy extraction process has not been systematically established.

In our previous work, we investigated how radiative cooling modifies the structure and dynamics of MADs. In \citet{Singh25}, we identified a critical accretion rate, $\dot{M}_{\rm crit}\approx10^{-5.5}\dot{M}_{\rm Edd}$, above which synchrotron cooling becomes dynamically important. We showed that the associated reduction in gas pressure changes the magnetic support of the disk and affects both the horizon magnetic flux and jet efficiency. In a subsequent study, \citet{Singh+26}, we examined the internal structure of cooled MADs in greater detail, showing that increasing cooling produces thinner and denser accretion filaments and modifies the distribution of matter and magnetic field in the inner flow. While these studies established that cooling influences both the global magnetic properties and the internal structure of MADs, they did not establish how the resulting changes in the inner flow translate into the suppression of electromagnetic energy transport and how this process depends on BH spin.

In particular, the dependence of electromagnetic energy transport on the magnetic-field structure and rotational motion of the accreting plasma deserves further investigation. Although the horizon magnetic flux is a primary determinant of BZ power, it does not, by itself, fully characterize the radial transport of electromagnetic energy in a dynamically evolving accretion flow. The magnetic contribution to the radial energy flux also depends on the orientation and relative strengths of the magnetic-field components and their coupling to the rotational motion of the plasma. Radiative cooling can therefore influence jet production through changes in the plasma dynamics and magnetic-field configuration of the inner flow, in addition to its effects on the accumulated magnetic flux as shown in \citet{Singh25,Singh+26}. In particular, a reduction of the toroidal velocity of the gas may weaken the toroidal magnetic field relative to the radial component, potentially modifying or suppressing the outward electromagnetic energy flux. 
Determining how this process operates is essential for understanding the response of MAD jets to radiative cooling and is the main motivation of the present work.

An additional motivation comes from observations of BH XRBs, which exhibit a strong connection between their accretion states and jet activity. In the hard X-ray state, these systems commonly produce steady, compact, partially self-absorbed radio jets. During the transition towards the soft state, the compact radio emission is strongly suppressed, while transient relativistic ejecta can be launched during the transition \citep{Fender2004}. Observations of individual outbursts have further demonstrated that the compact jet can undergo rapid structural and spectral changes as the accretion state evolves \citep[e.g.][]{Russel+20}. Although the precise physical mechanism responsible for jet suppression remains an open question, changes in the thermodynamic and magnetic properties of the inner accretion flow are natural candidates. Understanding how radiative cooling affects the efficiency of spin-powered jets in MADs may therefore provide insight into one of the possible physical processes contributing to the observed evolution of jets in XRBs. We emphasize that the present simulations are not intended to reproduce the full accretion-state transition, but rather to isolate the influence of cooling on the inner-flow dynamics and electromagnetic energy extraction.

In this work, we extend our previous investigation to examine the dependence of jet efficiency on BH spin and mass accretion rate in radiatively cooled MADs. We perform three-dimensional GRMHD simulations for BH spins $a_*=-0.94$, $0$, and $0.94$, considering mass accretion rates ranging from $10^{-7}$ to $10^{-4}\dot{M}_{\rm Edd}$. We find that the response of jet efficiency to increasing accretion rate is strongly dependent on BH spin. For a non-spinning BH, the jet efficiency remains negligible throughout the explored range. For a rapidly spinning retrograde BH, the efficiency decreases from approximately $20\%$ at low accretion rates to nearly zero at the highest accretion rate considered. The prograde case exhibits an even stronger response: the efficiency decreases from approximately $100\%$ at $10^{-7}\dot{M}_{\rm Edd}$, followed by a sharp reduction to approximately $40\%$ at $10^{-6}\dot{M}_{\rm Edd}$ and subsequently approaches zero as the accretion rate increases further.

By examining the individual contributions to the radial energy flux, we associate this suppression with a reduction in the magnetic contribution to the outward energy transport, accompanied by a decrease in the angular velocity of the gas. We further demonstrate analytically that when the rotational motion becomes sufficiently suppressed and the toroidal magnetic field becomes highly subdominant to the radial component, the outgoing Poynting flux asymptotically vanishes. These results demonstrate that radiative cooling can modify the spin dependence of jet production by changing the dynamical, and in particular the toroidal velocity, and magnetic properties of the inner accretion flow. Our results also identify a potential mechanism through which cooling can suppress spin-powered jets even in systems that maintain a substantial magnetic field near the BH.

The paper is organized as follows. Section~\ref{sec:numerics} describes the numerical setup and initial conditions. Section~\ref{sec:results} presents the spin- and accretion-rate dependence of the energy flux, the corresponding decomposition of the stress-energy tensor, and the changes in the azimuthal motion of the flow. We also provide an analytical interpretation of the suppression of the magnetic energy flux. Section~\ref{sec:discussion} discusses the physical implications and the possible connection to jet quenching in BH X-ray binaries, while Section~\ref{sec:conclusions} summarizes our main findings.

\section{Numerical Methods and Simulation Setup}
\label{sec:numerics}

\subsection{Numerical setup}

We perform three-dimensional (3D) general relativistic magnetohydrodynamic (GRMHD) simulations using the GPU-accelerated code \texttt{cuHARM} \citep{Begue2023}. The code is based on the HARM framework \citep{Gammie_2003,Noble+06} and employs a finite-volume scheme to evolve the GRMHD equations under the ideal-MHD approximation. These equations describe the conservation of rest mass, energy and momentum, together with the induction equation governing the evolution of the magnetic field. The fluid and electromagnetic contributions to the total stress-energy tensor are given by
\begin{equation}
    T^\mu{}_\nu =
    (h+b^2)u^\mu u_\nu
    +\left(p+\frac{b^2}{2}\right)\delta^\mu{}_\nu
    -b^\mu b_\nu ,
    \label{eq:stress_energy}
\end{equation}
where $u^\mu$ is the fluid four-velocity, $h=\rho+\epsilon+p$ is the gas enthalpy density, $\rho$ is the rest-mass density, $\epsilon$ is the internal energy density, and $p$ is the gas pressure. The magnetic four-vector is denoted by $b^\mu$, with $b^2=b_\mu b^\mu$ corresponding to twice the magnetic pressure. The factor of $\sqrt{4\pi}$ is absorbed into the definition of the magnetic field. The divergence-free condition of the magnetic field is maintained numerically using the flux-interpolated constrained transport (flux-CT) method \citep{Toth+00,Gammie_2003}.

The simulations are carried out in Kerr--Schild coordinates $(t,r,\theta,\phi)$, with a modified Kerr--Schild (MKS) coordinate transformation \citep{Mckinney+04}. This coordinate system provides enhanced resolution close to the BH and in the equatorial region, where the accretion flow is concentrated. A cylindrical deformation is also applied near the polar axis at small radii to improve the numerical treatment of the region surrounding the axis. The computational domain extends from $r_{\min}=0.87r_{\rm H}$ to $r_{\max}=5\times10^3r_g$, where
$r_{\rm H}=r_g(1+\sqrt{1-a_*^2})$ is the event horizon radius and $r_g=GM_{\rm BH}/c^2$ is the gravitational radius. The full angular domain is covered, with $\theta\in[0,\pi]$ and $\phi\in[0,2\pi]$. The inner radial boundary is therefore located inside the event horizon, allowing the accreting material to flow through the horizon without affecting the exterior solution.

The GRMHD evolution is performed in geometrized units, setting $G=c=M_{\rm BH}=1$. Consequently, lengths and times in the simulations are expressed in units of $r_g$ and $t_g=r_g/c$, respectively. Since the inclusion of radiative losses requires a physical density normalization, we also specify the mass and density scales following the procedure described in \citet{Bronz+18}. We adopt a BH mass of $M_{\rm BH}=4\times10^6\,M_\odot$, corresponding to Sagittarius A$^\star$. This fixes the physical length and time scales of the system.

For a target mass accretion rate $\dot{M}=\kappa\dot{M}_{\rm Edd}$, the corresponding physical mass and density units are defined as
$\mathcal{M}=\kappa\dot{M}_{\rm Edd}\mathcal{T}$, and $\bar{\rho}_{\rm ph}=\mathcal{M}/\mathcal{L}^3$,
where $\mathcal{L}=r_g$ and $\mathcal{T}=r_g/c$. Here, $\kappa$ is the dimensionless target accretion rate, and we define the Eddington accretion rate as $\dot{M}_{\rm Edd}=L_{\rm Edd}/(0.1c^2)$. The resulting density normalization is used to convert the dimensionless GRMHD quantities into their corresponding physical values.

To determine the appropriate normalization for each target accretion rate, we first evolve a reference simulation without radiative losses and measure its mass accretion rate in code units. The density normalization is then adjusted such that the measured rate corresponds to the desired physical accretion rate in units of $\dot{M}_{\rm Edd}$.

\subsection{Radiative cooling}
To account for radiative energy losses, we incorporate a local cooling source term into the energy-momentum conservation equations. The total cooling rate per unit volume is given by
\begin{equation}
    \Lambda=q^-_{\rm syn}+q^-_{\rm br},
    \label{eq:cooling_rate}
\end{equation}
where $q^-_{\rm syn}$ and $q^-_{\rm br}$ are the cooling rates due to thermal synchrotron and bremsstrahlung emission, respectively. We adopt the cooling prescriptions described in \citet{Singh25,Singh+26}, following \citet{1986rpa..book.....R,Esin+96,Fragile+09}. The bremsstrahlung contribution includes both electron-ion and electron-electron interactions, while synchrotron emission is treated in the optically thin approximation. The radiative losses enter the GRMHD evolution as a local energy-momentum sink, with the corresponding four-force taken to be parallel to the fluid four-velocity. We note that the cooling is local and no effect of radiation transport is taken into account.

We do not include inverse-Compton cooling. A consistent calculation of this process requires knowledge of the local photon field, which is not evolved in the present numerical framework. Previous GRMHD studies have found Compton cooling to be subdominant in the sub-Eddington regime considered here \citep{Dibi+12,Yoon+20,dihingia+23}. Accordingly, we restrict the present parameter survey to mass accretion rates $\dot{M}\leq10^{-4}\dot{M}_{\rm Edd}$, and do not extrapolate our results to higher accretion rates where a more complete treatment of the radiation field may be required. Importantly, the onset of the strong suppression in jet efficiency identified in this work occurs at approximately $10^{-6}\dot{M}_{\rm Edd}$, well within the explored range. Thus, the transition of interest is captured without requiring an extension to higher accretion rates. A more detailed description of the cooling implementation and the physical assumptions entering the radiative prescriptions is provided in \citet{Singh+26}.

The electron temperature required to evaluate the cooling rates is prescribed as $T_e=T_p/3$, where $T_p$ is the proton temperature. Several previous works have used this ratio to be around 3--10. \citep{Dibi+12,Drappaeu+13,Yoon+20}. Thus, the simulations evolve a single fluid, with the electron temperature determined from the gas thermodynamic variables rather than through an independent electron energy equation. We neglect electron-positron pair production and assume equal electron and proton number densities.

\subsection{Initial conditions and simulation parameters}

We initialize the simulations with an axisymmetric torus in hydrostatic equilibrium around a Kerr BH, following the equilibrium solution of \citet{Fishbone+76}. The initial torus is characterized by its inner radius, $r_{\rm in}$, and the location of its maximum gas pressure, $r_{\rm p,max}$. We adopt $r_{\rm in}=20r_g$ and $r_{\rm p,max}=41r_g$, corresponding to an initially extended accretion torus. To initiate the development of magnetohydrodynamic turbulence and accretion, small random perturbations with an amplitude of $4\%$ are introduced into the gas pressure, following the procedure commonly used in GRMHD simulations \citep{Begue2023,GQZ+23}.

The initial magnetic field is introduced through a single poloidal loop specified by the azimuthal component of the vector potential, following \citet{Wong+21}. The radial and polar components of the vector potential are set to zero, while its azimuthal component is prescribed as
\begin{equation}
    A_\phi =
    \max\left[
    0,\,
    \left(\frac{\rho}{\rho_{\max}}\right)
    \left(\frac{r}{r_{\rm in}}\sin\theta\right)^3
    \exp\left(-\frac{r}{400}\right)-0.2
    \right],
    \label{eq:vector_potential}
\end{equation}
where $\rho_{\max}$ =1 is the maximum density of the initial torus. 
This prescription produces a closed poloidal magnetic loop initially confined to the torus. The magnetic-field strength is normalized such that the maximum ratio of gas pressure to magnetic pressure in the initial torus is $\beta_{\max}=2p_{\rm g,max}/p_{\rm b,max}=100$. This initial configuration provides sufficient poloidal magnetic flux for the system to evolve into the magnetically arrested disk (MAD) state.

The simulations used in this study are the same as those presented in \citet{Singh+26}. We remind their main characteristics and refer the reader to \citet{Singh+26} for details. We investigate three BH spin parameters, $a_*=-0.94$, $0$, and $+0.94$, representing rapidly rotating retrograde, non-spinning, and rapidly rotating prograde BHs, respectively. For each spin, we consider mass accretion rates spanning $10^{-7}\dot{M}_{\rm Edd}$ to $10^{-4}\dot{M}_{\rm Edd}$, in addition to a reference simulation without radiative losses. The computational resolution is $N_r\times N_\theta\times N_\phi=256\times128\times128$ or $256\times128\times256$, depending on the simulation. In particular, the non-spinning BH simulations uses $256\times128\times256$ cells, as described in \citet{Singh+26}.

All simulations are evolved up to a final time of $t=3\times10^4t_g$. This allows the initial transient to subside and the MAD configuration to become established, with approximate inflow--outflow equilibrium reached within the inner 30$r_g$. Unless otherwise stated, the time-averaged quantities presented in this work are calculated over the interval $1.5\times10^4t_g\leq t\leq3\times10^4t_g$; the jet efficiencies in Section~\ref{sec:results} are averaged over the time interval $2.0\times10^4t_g\leq t\leq3\times10^4t_g$. A more detailed description of the numerical implementation and the underlying simulation framework can be found in \citet{Begue2023} and \citet{Singh+26}.

\section{Results}
\label{sec:results}

\subsection{Effect of cooling on the jet efficiency}

We begin by examining how radiative cooling affects the jet efficiency for different BH spins. Following the definition adopted in \citet{GQZ+23}, we calculate the efficiency from the total radial energy flux and the mass accretion rate as
\begin{equation}
    \eta_{\rm jet}(r)=1+\frac{\dot{E}(r)}{\dot{M}(r)},
    \label{eq:jet_efficiency}
\end{equation}
where $\dot{E}(r)$ and $\dot{M}(r)$ are the energy and mass fluxes through a spherical surface at radius $r$, respectively. They are defined as
\begin{equation}
    \dot{E}(r)=
    -\int_0^{2\pi}\int_0^\pi
    T^r{}_t\sqrt{-g}\,d\theta\,d\phi,
    \label{eq:energy_flux}
\end{equation}
and
\begin{equation}
    \dot{M}(r)=
    \int_0^{2\pi}\int_0^\pi
    \rho u^r\sqrt{-g}\,d\theta\,d\phi,
    \label{eq:mass_flux}
\end{equation}
where $T^r{}_t$ is the radial energy flux component of the stress-energy tensor and $\sqrt g$ is the determinant of the spacetime metric. The negative sign in Equation \ref{eq:energy_flux} ensures that the energy flux is positive for outward energy transport. We evaluate both fluxes at $r=5r_g$ rather than at $r_H$, where the influence of numerical density floors in the highly magnetized regions near the BH is smaller. 

\begin{figure}
    \centering
    \includegraphics[width=0.5\linewidth]{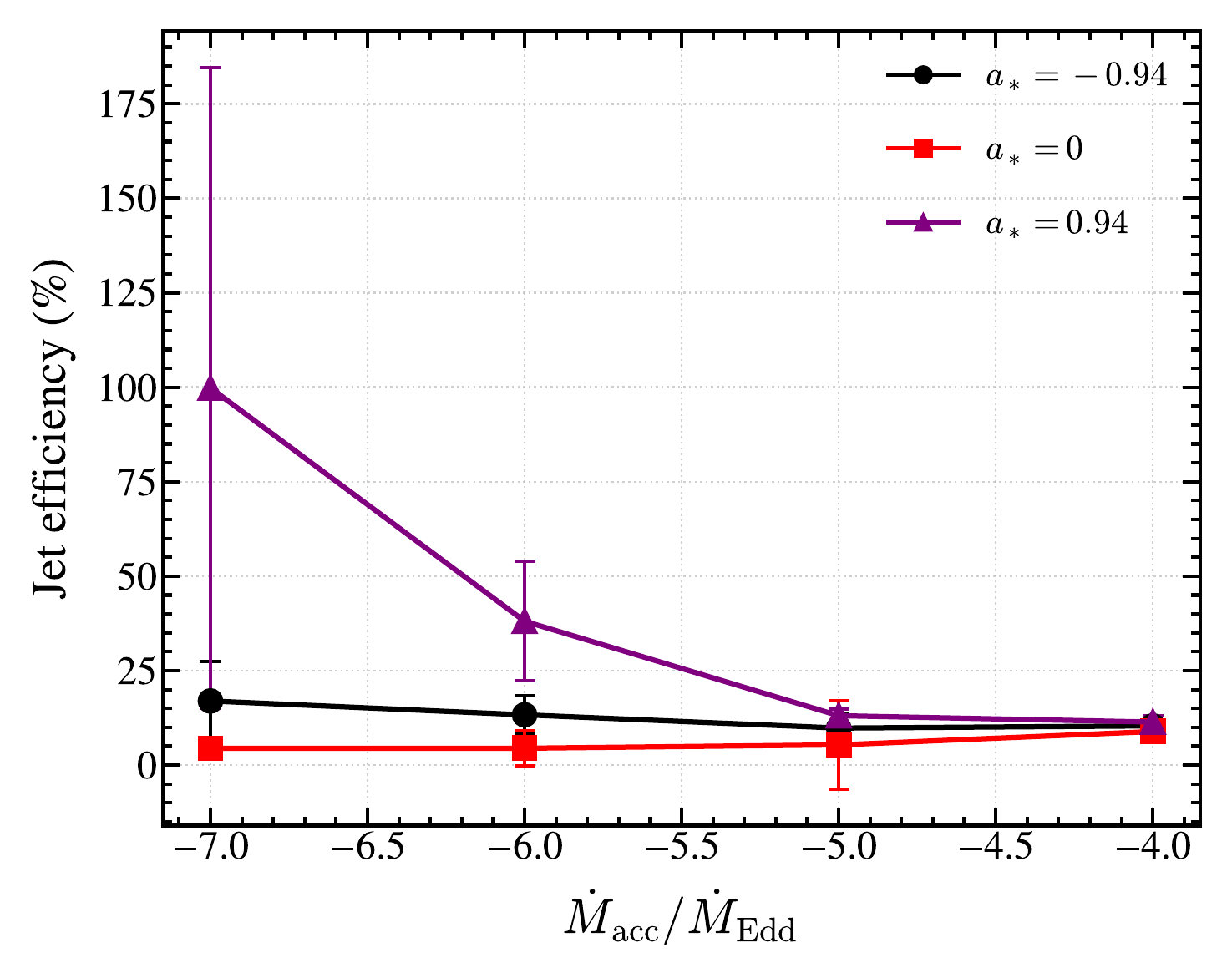}
    \caption{Jet efficiency, $\eta_{\rm jet}$, as a function of the mass accretion rate for three BH spin parameters: $a_*=-0.94$, $0$, and $+0.94$. The efficiency is calculated from the time-averaged radial energy and rest-mass fluxes through a spherical surface at $r=5r_{\rm g}$. For the non-rotating case ($a_*=0$), the efficiency remains close to zero across the entire range of accretion rates. In the retrograde case ($a_*=-0.94$), the efficiency decreases from approximately $20\%$ at the lowest accretion rate to nearly zero at $\dot{M}=10^{-4}\,\dot{M}_{\rm Edd}$. The most
pronounced variation is observed for the rapidly rotating prograde case ($a_*=+0.94$), where the efficiency drops sharply from approximately $100\%$ at $\dot{M}=10^{-7}\,\dot{M}_{\rm Edd}$ to nearly zero at $\dot{M}=10^{-4}\,\dot{M}_{\rm Edd}$.}

    \label{fig:jet_efficiency}
\end{figure}

Figure~\ref{fig:jet_efficiency} shows the resulting jet efficiency as a function of the mass accretion rate, for BH spins $a_*=-0.94$, $0$, and $+0.94$. A clear dependence on both BH spin and mass accretion rate is observed. In particular, increasing the accretion rate, and consequently the strength of radiative cooling, leads to a systematic suppression of the jet efficiency for both rapidly rotating BHs. However, the magnitude and character of this suppression differ considerably between the prograde and retrograde configurations.

For the non-spinning BH, the jet efficiency remains negligible throughout the entire range of accretion rates considered. Increasing the cooling rate does not produce a significant enhancement or suppression of the outflow efficiency, which remains close to zero. This behavior is consistent with the absence of rotational energy extraction from a non-spinning BH through the Blandford--Znajek mechanism.

The retrograde configuration ($a_*=-0.94$) exhibits a small jet efficiency at low accretion rates, initially around $20\%$. As the accretion rate increases, the efficiency gradually decreases, eventually approaching zero at $\dot{M}=10^{-4}\dot{M}_{\rm Edd}$. Thus, although the retrograde configuration initially supports an energetic outflow, this contribution is progressively suppressed as radiative cooling becomes more important.

The most pronounced evolution is observed for the rapidly rotating prograde BH ($a_*=+0.94$). In the absence of radiative cooling, the jet efficiency reaches approximately $120\%$ \citep{Singh25}, indicating that the energy extracted from the BH spin exceeds the rest-mass energy supplied by the accreting material. Even at the lowest accretion rate considered in this paper, $10^{-7}\dot{M}_{\rm Edd}$, the efficiency is already reduced to approximately $100\%$. With a further increase in the accretion rate, the efficiency drops sharply to approximately $40\%$, before decreasing further and approaching zero at the highest accretion rates. The reduction is therefore particularly strong for the rapidly rotating prograde BH, for which disk cooling eventually results in the suppression of the energy outflow.

These results demonstrate that the response of jet production to radiative cooling is strongly dependent on BH spin. While the non-spinning configuration exhibits negligible efficiency throughout, both rotating configurations progressively lose their ability to sustain energetic outflows as the accretion rate increases. The effect is especially substantial for the rapidly rotating prograde BH, despite its high efficiency in the non-radiative limit.

\subsubsection{Decomposition of the radial energy flux}
\label{sec:radial_decomposition}
To investigate the physical origin of the reduction in jet efficiency, we examine the individual contributions to the radial energy flux. In ideal GRMHD, the mixed-component stress-energy tensor can be decomposed as
\begin{equation}
    T^r{}_t =
    \underbrace{h u^r u_t}_{\mathrm{Gas\ enthalpy}}
    +
    \underbrace{p\delta^r_t}_{\mathrm{Gas\ pressure}}
    +
    \underbrace{b^2u^r u_t}_{\mathrm{Magnetic\ bulk}}
    +
    \underbrace{\frac{b^2}{2}\delta^r_t}_{\mathrm{Magnetic\ pressure}}
    -
    \underbrace{b^r b_t}_{\mathrm{Magnetic\ tension}},
    \label{eq:stress_energy_decomposition}
\end{equation}
This decomposition separates the radial energy flux into three contributions: gas enthalpy,  magnetic bulk, and magnetic tension since the other two components namely gas pressure and magnetic pressure are zero for the mixed component $T^r{}_t$. 
The latter can be combined to give the net electromagnetic contribution,
\begin{equation}
    T^r{}_{t,\rm EM}
    =
    b^2u^r u_t-b^r b_t.
    \label{eq:magnetic_energy_flux}
\end{equation}
This algebraic sum determines the net magnetic contribution to the radial energy flux. In particular, a substantial cancellation between these terms can result in a small net electromagnetic energy flux, even when the individual magnetic contributions are significant.

We calculate the gas enthalpy, magnetic bulk, and magnetic tension contributions independently at $r=5r_g$ for all three BH spins and accretion rates. In addition to their contributions integrated over the spherical surface, we examine their distribution with polar angle to distinguish the energy transport associated with the accretion disk from that in the polar funnel, where the relativistic jets are launched.

\begin{figure}
    \centering
    \includegraphics[width=\linewidth]{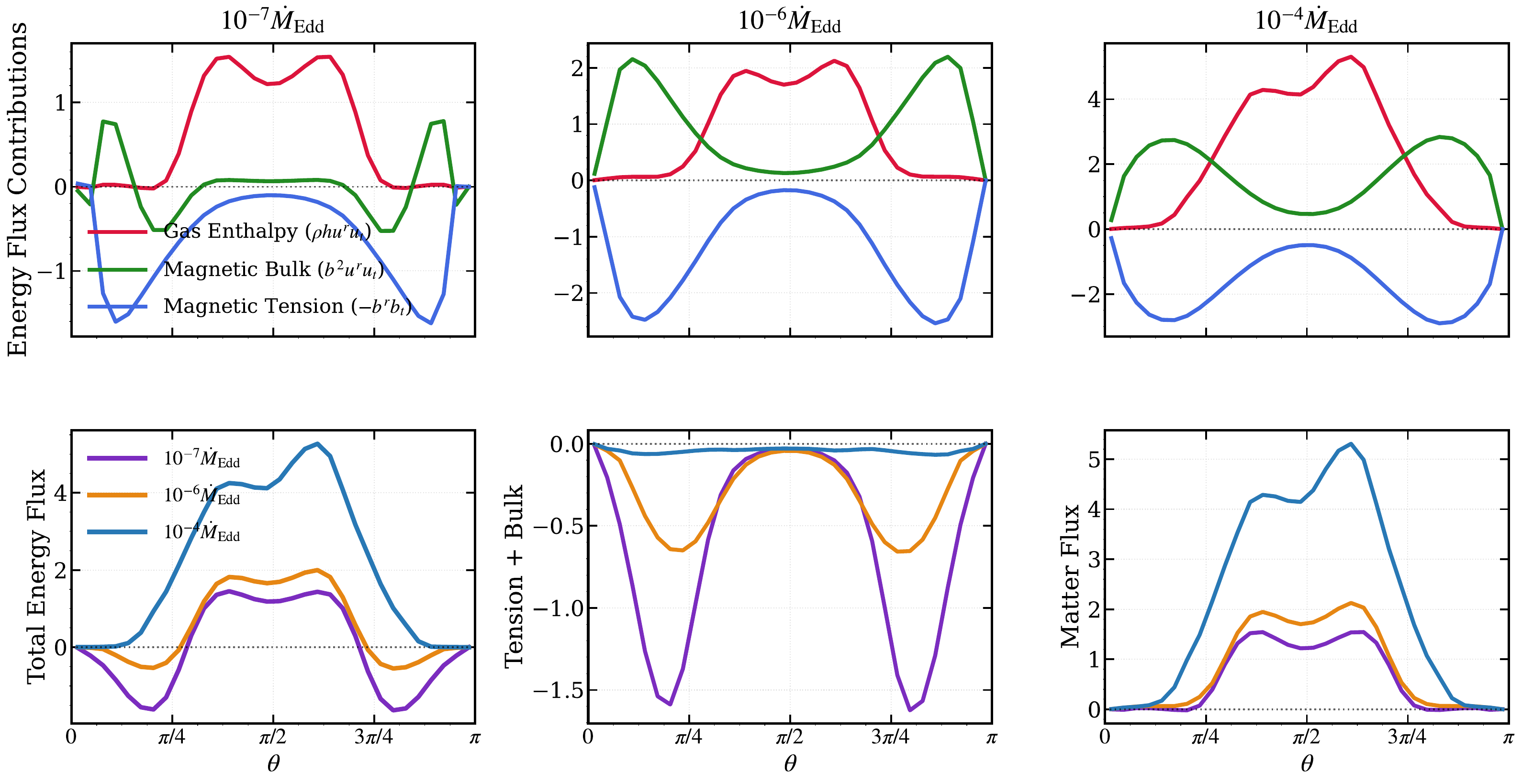}
    \caption{ Decomposition of the radial energy flux, $T^r{}_t$, at $r=5r_{\rm g}$ for the BH with spin $a_*=+0.94$. The upper three panels show the individual contributions from gas enthalpy (red), magnetic tension (blue), and magnetic bulk (green). The lower panels show the total radial energy flux and its matter and electromagnetic contributions (obtained by summing the magnetic bulk and magnetic tension terms) for different mass accretion rates. The colour coding distinguishes the
    three accretion rates, $\dot{M}=10^{-7}$ (purple), $10^{-6}$ (orange), and $10^{-4}\,\dot{M}_{\rm Edd}$ (blue). At low accretion rates, the magnetic tension and magnetic bulk contributions exhibit a substantial residual, particularly in the polar funnel region, resulting in a significant net electromagnetic energy flux. As the accretion rate increases, these two contributions increasingly cancel, leading to a strong reduction in the net electromagnetic energy flux, which becomes nearly negligible at $\dot{M}=10^{-4}\,\dot{M}_{\rm Edd}$.}
    \label{fig:energy_flux_pro}
\end{figure}

Figure \ref{fig:energy_flux_pro} shows the individual contributions to the total energy flux, $T^r{}_t$, measured at $r=5r_{\rm g}$ for a rapidly rotating prograde BH with spin parameter $a=+0.94$. The upper panels display the contributions from the gas enthalpy (red), magnetic tension (blue), and magnetic bulk (green). The lower panels represent total radial energy flux and separate the total radial energy flux into its matter and electromagnetic contributions for the different mass accretion rates, with colours corresponding to those used in the other panels. The electromagnetic contribution is the sum of the magnetic bulk and tension terms. This decomposition allows us to examine how the competing magnetic contributions determine the net electromagnetic energy transport and how this changes with accretion rate.

At the lowest accretion rate, $\dot{M}=10^{-7}\,\dot{M}_{\rm Edd}$, the magnetic tension and magnetic bulk contributions exhibit a substantial imbalance, particularly in the polar funnel region. Consequently, their partial cancellation leaves a significant residual magnetic energy flux, which gets transported by the jet to the infinity. This net magnetic contribution is consistent with the high jet efficiencies obtained in these simulations. As the accretion rate increases, however, the difference between the two magnetic contributions progressively decreases, indicating increasingly efficient cancellation between magnetic tension and magnetic bulk. This trend is particularly pronounced in the funnel region, where the net magnetic energy flux is strongest in the low-accretion-rate models. At the highest accretion rate considered, $\dot{M}=10^{-4}\,\dot{M}_{\rm Edd}$, the two contributions nearly cancel out each other, leaving only a small residual electromagnetic energy flux. Thus, the net magnetic energy transport associated with the jet becomes strongly suppressed. This reduction in the residual electromagnetic flux closely tracks the decline in jet efficiency with increasing accretion rate in the rapidly rotating prograde configuration.

For the non-spinning BH, the magnetic bulk and magnetic tension contributions largely balance one another, resulting in a very small net magnetic contribution to the radial energy flux. A tiny residual magnetic contribution is present in the non-radiative and lowest-accretion-rate models, but it becomes progressively weaker as the accretion rate increases. At the highest accretion rates, the two magnetic contributions nearly cancel out, leaving the gas enthalpy term as the dominant contribution to the total energy flux. This matter contribution mainly represents energy carried with the accreting gas and does not provide a substantial excess of outward energy over the advected rest-mass flux. Consequently, there is little net outward electromagnetic energy transport, consistent with the negligible jet efficiency found for this configuration.

A similar trend is obtained for the retrograde BH. At low accretion rates, the magnetic bulk and tension contributions do not completely cancel, leaving a finite net magnetic contribution, particularly in the funnel region. This is consistent with the initial efficiency of approximately $20\%$. As the accretion rate increases, the cancellation between the two contributions becomes progressively more complete, reducing the net magnetic energy flux. At the highest accretion rates, the magnetic contribution becomes very small, consistent with the vanishing jet efficiency.

The comparison between the three spin configurations therefore reveals a common trend: increasing radiative cooling reduces the net magnetic contribution to the outward radial energy flux. The extent of this reduction depends on BH spin, with the initially large magnetic contribution in the rapidly rotating prograde configuration undergoing the most pronounced suppression. Importantly, this behavior is not determined simply by the magnitude of either magnetic term considered separately, but by the degree of cancellation between magnetic energy advection and magnetic tension. The reduction in their net contribution provides a direct explanation for the decrease in jet efficiency with increasing accretion rate.

\subsubsection{Connection with the azimuthal motion of the accretion flow}

The analysis of Section~\ref{sec:radial_decomposition} demonstrates that the suppression of jet efficiency is associated with a reduction in the net magnetic contribution to the radial energy flux. To understand the possible connection with the rotational dynamics of the accretion flow, we recall that the magnetic contribution is given by $T^r{}_{t,\rm EM}=b^2u^ru_t-b^rb_t$. In Kerr--Schild coordinates, the covariant temporal components contain contributions from the azimuthal components through the off-diagonal metric terms:
\begin{equation}
    \begin{aligned}
        u_t &= g_{tt}u^t+g_{tr}u^r+g_{t\phi}u^\phi,\\
        b_t &= g_{tt}b^t+g_{tr}b^r+g_{t\phi}b^\phi.
    \end{aligned}
    \label{eq:covariant_time_components}
\end{equation}

The azimuthal motion enters the energy flux through
$u_t$, while the toroidal magnetic-field component enters through
$b_t$ and $b^2$. Our simulation diagnostics show that the toroidal magnetic-field component remains highly subdominant to the radial component in the inner region and does not exhibit a significant systematic variation with accretion rate. We therefore do not discuss its radial profiles further. The radial four-velocity $u^r$ also enters the energy flux explicitly and through $u_t$; its contribution is retained in the full energy-flux calculation and is not assumed to be constant. Here, we focus on the azimuthal component because its radial distribution exhibits a clear dependence on both the accretion rate and BH spin.

\begin{figure}
    \centering
    \includegraphics[width=0.5\linewidth]{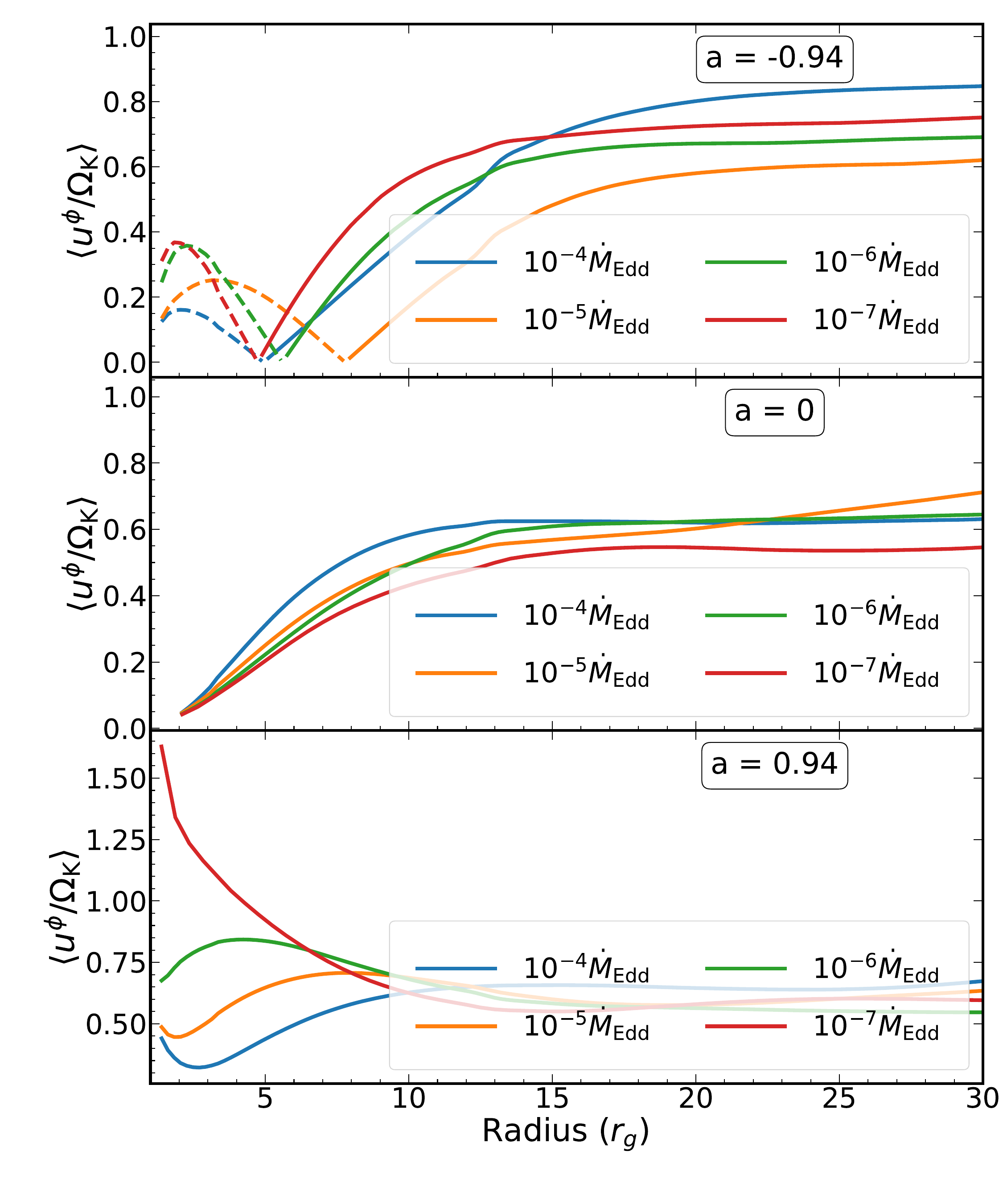}
    \caption{ Radial profiles of the normalized covariant azimuthal component, $u^\phi/\Omega_{\rm K}$, for the three BH spin configurations: $a_*=-0.94$ (top), $a_*=0$ (middle), and $a_*=+0.94$ (bottom). Different colours represent different mass accretion rates: $\dot{M}=10^{-7}\,\dot{M}_{\rm Edd}$ (red), $10^{-6}\,\dot{M}_{\rm Edd}$ (orange), $10^{-5}\,\dot{M}_{\rm Edd}$ (green), and $10^{-4}\,\dot{M}_{\rm Edd}$ (blue). The dependence of $u^\phi/\Omega_{\rm K}$ on the accretion rate varies significantly with BH spin. For the non-rotating case ($a=0$), the profiles remain nearly identical across the different accretion rates, with only a modest enhancement in $u^\phi/\Omega_{\rm K}$ for the highest accretion rate near $r\sim10\,r_{\rm g}$. In contrast, for the rapidly rotating prograde case ($a=+0.94$), increasing the accretion rate leads to a progressively stronger reduction in $u^\phi/\Omega_{\rm K}$ close to the BH, accompanied by an outward displacement of the radius at which $u^\phi/\Omega_{\rm K}$ reaches its maximum. The rapidly rotating retrograde case ($a=-0.94$) exhibits a broadly similar dependence on accretion rate, although, notably, for the highest accretion rate, the peak of $u^\phi/\Omega_{\rm K}$ shifts back towards the BH.}
    \label{fig:uphi}
\end{figure}

Figure~\ref{fig:uphi} shows the radial profiles of the normalized covariant azimuthal four-velocity component, $u^\phi/\Omega_{\rm K}$, for the three BH spins and all mass accretion rates. Here, $v_{\rm K}$ denotes the Keplerian angular velocity, which depends on the radial coordinate and the dimensionless BH spin parameter, $a_*$, through $\Omega_{\rm K} = (r^{3/2}+a_*)^{-1}$, where $r$ is expressed in units of $GM/c^2$.
The different panels correspond to the three spin configurations, while the individual curves represent the different accretion rates. We find that the response of the azimuthal motion to increasing accretion rate is itself strongly dependent on BH spin.

For the non-spinning BH, the azimuthal velocity exhibits only relatively modest changes with increasing accretion rate. A slight increase in $u^\phi/\Omega_{\rm K}$ is observed around $r\sim10r_g$ as the accretion rate increases. However, as the flow approaches the BH, $u^\phi/\Omega_{\rm K}$ decreases, and the profiles converge to similar values near the horizon, largely independent of the accretion rate. Thus, despite the changes in the intermediate radial region, the rotational motion of the gas in the innermost region remains approximately unchanged across the different cooling rates.

A considerably different behaviour is observed for
the prograde BH ($a_*=+0.94$). Increasing the accretion rate
leads to a reduction in $u^\phi/\Omega_{\rm K}$ at a given radius,
with the differences becoming particularly pronounced close
to the BH. At low accretion rates, $u^\phi/\Omega_{\rm K}$ continues
to increase towards smaller radii. At higher accretion rates,
starting around $\dot{M}\sim10^{-6}\dot{M}_{\rm Edd}$, this
inward increase is no longer maintained, and the normalized
profiles become increasingly suppressed in the innermost
region. Thus, increasing cooling modifies both the magnitude
and radial distribution of the azimuthal four-velocity,
over the same accretion-rate range in which the net magnetic
contribution to the radial energy flux decreases substantially.

The retrograde configuration ($a_*=-0.94$) also
exhibits a strong but non-monotonic response to increasing
accretion rate. At larger radii, the gas rotates opposite
to the BH spin, whereas $u^\phi$ changes sign in the
innermost region. The radial location of this sign reversal
depends on the accretion rate. Initially, increasing the
accretion rate shifts the transition towards larger radii.
However, at the highest accretion rate, it moves back
towards the BH. Thus, unlike the prograde configuration,
the response of the retrograde flow is characterized by
a non-monotonic displacement of the radius at which the
azimuthal four-velocity changes sign.

Overall, the response of the normalized azimuthal
four-velocity to increasing accretion rate depends strongly
on BH spin. While the non-spinning configuration exhibits
relatively small changes, both rotating configurations
show substantial modifications to their inner rotational
profiles. These changes occur over the same accretion-rate
range in which the net magnetic contribution to the radial
energy flux decreases. This correspondence motivates
examining the connection between the azimuthal motion and
the magnetic bulk and tension contributions to the energy
flux, although it does not by itself establish a causal
relationship between them.

\subsection{Analytical interpretation of the magnetic energy-flux suppression}
\label{sec:analytical_proof}

\subsubsection{Analytical estimate}
We consider the limiting configuration in which the meridional motion and magnetic field components are negligible, such that $u^\theta\simeq b^\theta\simeq0$. Furthermore, we consider the limit in which the azimuthal motion of the gas becomes strongly suppressed, $u^\phi\rightarrow0$, while the toroidal magnetic field becomes subdominant to the radial component, $b^\phi/b^r\rightarrow0$. In this limit, the fluid four-velocity and magnetic four-vector have only temporal and radial components:
\begin{equation}
    u^\mu=(u^t,u^r,0,0),
    \qquad
    b^\mu=(b^t,b^r,0,0).
\end{equation}

The magnetic four-vector is orthogonal to the fluid four-velocity, $b^\mu u_\mu=0$, while the fluid four-velocity is normalized according to $u^\mu u_\mu=-1$. Since both vectors lie in the two-dimensional $(t,r)$ subspace, the normalized magnetic four-vector spans the unique spacelike direction orthogonal to the fluid four-velocity in this subspace.

Defining $s^\mu=b^\mu/\sqrt{b^2}$, we have $s^\mu s_\mu=1$ and $s^\mu u_\mu=0$. The completeness relation for these two orthonormal directions can therefore be written as
\begin{equation}
    \delta^\alpha{}_\beta
    =
    -u^\alpha u_\beta+s^\alpha s_\beta,
    \qquad \alpha,\beta\in\{t,r\}.
\end{equation}
Substituting the definition of $s^\mu$ gives
\begin{equation}
    b^\alpha b_\beta
    =
    b^2\left(\delta^\alpha{}_\beta
    +u^\alpha u_\beta\right).
    \label{eq:magnetic_identity}
\end{equation}

Taking $\alpha=r$ and $\beta=t$, and using $\delta^r{}_t=0$, we immediately obtain
\begin{equation}
    b^rb_t=b^2u^ru_t.
    \label{eq:magnetic_cancellation}
\end{equation}
Consequently, the two magnetic contributions to equation~(\ref{eq:magnetic_energy_flux}) cancel exactly:
\begin{equation}
    T^r{}_{t,\rm mag}
    =
    b^2u^ru_t-b^rb_t=0.
    \label{eq:zero_poynting}
\end{equation}

Thus, when the azimuthal motion is suppressed and the magnetic field becomes predominantly radial, the magnetic bulk and tension contributions become equal in magnitude and opposite in sign. The resulting radial electromagnetic energy flux vanishes, even though the magnetic field itself need not vanish.
The above derivation establishes a cancellation in the limiting configuration. In the actual simulations, the meridional and azimuthal components need not vanish completely. We therefore expect the cancellation to be approached asymptotically as the rotational motion decreases and the radial magnetic-field component becomes increasingly dominant.

\begin{figure}
    \centering
    \includegraphics[width=0.75\linewidth]{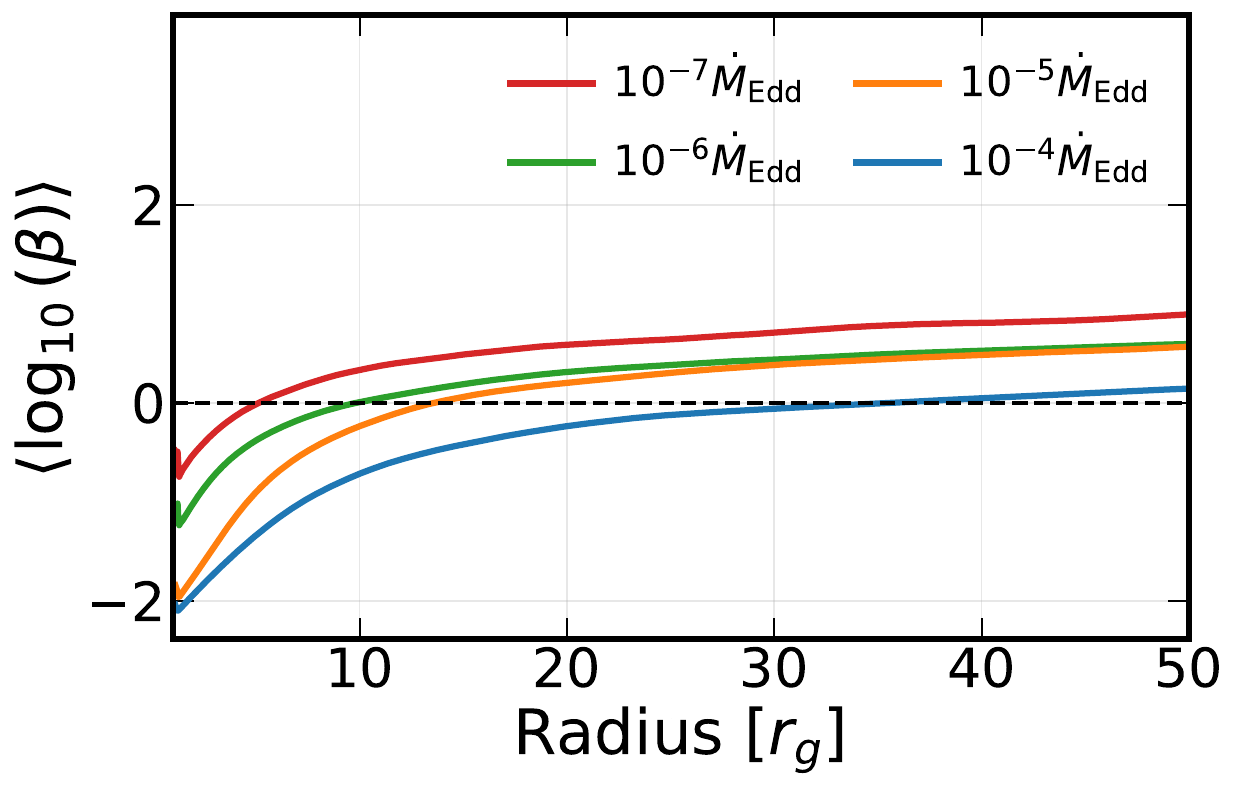}
    \caption{Radial profiles of the time-averaged logarithmic plasma beta,
    $\langle\log_{10}\beta\rangle$, for the rapidly rotating prograde BH
    ($a_*=+0.94$) at different mass accretion rates. The curves correspond
    to $\dot{M}=10^{-7}$ (red), $10^{-6}$ (orange), $10^{-5}$ (green),
    and $10^{-4}\dot{M}_{\rm Edd}$ (blue). The horizontal level
    $\langle\log_{10}\beta\rangle=0$ corresponds to equal gas and magnetic
    pressure. Negative values indicate a magnetically dominated region,
    whereas positive values indicate gas-pressure dominance in the
    logarithmically averaged profiles.}
    \label{fig:plasma_beta}
\end{figure}

\subsubsection{Physical interpretation of the limiting conditions} 

We now discuss the physical conditions under which the above configuration can develop. A useful quantity for
characterizing the relative importance of gas and magnetic pressure is the plasma-$\beta$, defined as
$\beta=p_{\rm g}/p_{\rm mag}$, where $p_{\rm g}$ and $p_{\rm mag}=b^2/2$ are the gas and magnetic pressures,
respectively. Figure~\ref{fig:plasma_beta} shows the radial profiles of the time-averaged logarithmic plasma-$\beta$,
$\langle\log_{10}\beta\rangle$, for the prograde BH $a_*=+0.94$ at different mass accretion rates.
Two trends are apparent: at a fixed radius, $\langle\log_{10}\beta\rangle$ decreases with increasing accretion rate,
while, for a given accretion rate, it increases with radius. Thus, increasing the accretion rate
shifts the inner flow towards lower values of the gas-to-magnetic pressure ratio. We define $r_\beta$ as the radius
at which $\langle\log_{10}\beta\rangle=0$, corresponding to a geometric mean of $\beta$ equal to unity. This radius
moves outward from approximately $5r_g$ at $\dot{M}=10^{-7}\dot{M}_{\rm Edd}$ to approximately $30r_g$ at
$10^{-4}\dot{M}_{\rm Edd}$.
It shows that radiative cooling progressively reduces the gas pressure relative to the magnetic pressure in the inner flow.

To estimate the magnetic field strength required to influence the rotational motion, we compare the magnetic tension force with the inertial force associated with the azimuthal motion of the gas. The magnetic tension force per unit volume can be estimated as
\begin{equation}
    f_{\rm tension}\sim\frac{B^2}{4\pi R_{\rm c}},
\end{equation}
where $R_{\rm c}$ is the curvature radius of the magnetic field lines. The corresponding inertial force per unit volume associated with the rotational motion is approximately
\begin{equation}
    f_{\rm inertia}\sim\frac{\rho v_\phi^2}{r},
\end{equation}
where $v_\phi$ is the local physical azimuthal velocity of the gas. Using the expression of the  Alfv\'en speed in the inner region of disk with
matter-inertia-dominated approximation, $v_A^2=B^2/(4\pi\rho)$, the ratio of these forces becomes
\begin{equation}
    \frac{f_{\rm tension}}{f_{\rm inertia}}
    \sim
    \left(\frac{v_A}{v_\phi}\right)^2
    \frac{r}{R_{\rm c}}.
    \label{eq:tension_inertia_ratio}
\end{equation}

In the MAD systems considered in this paper, the accretion disk is threaded by large scale magnetic flux tubes. For an order-of-magnitude estimate, we therefore assume that the curvature radius of the magnetic field lines making these flux tubes is comparable to the radial distance, $R_{\rm c}\sim r$. This is a simplifying geometrical assumption, as the actual curvature of the magnetic field lines may vary throughout the flow. Nevertheless, we consider this approximation to be reasonable in the inner region of the disk. Under this assumption, Equation~(\ref{eq:tension_inertia_ratio}) reduces to $f_{\rm tension}/f_{\rm inertia}\sim(v_A/v_\phi)^2$. Magnetic tension therefore becomes comparable to the rotational inertial force when $v_A\sim v_\phi$. 

Using $\beta=2p_{\rm g}/(B^2/4\pi)$ and $c_s^2\simeq\Gamma p_{\rm g}/\rho$, where $\Gamma$ is the adiabatic index, the corresponding critical plasma beta, in which the magnetic tension is equal to the gas inertial force can be estimated as
\begin{equation}
    \beta_{\rm crit}
    \sim
    \frac{2}{\Gamma}
    \left(\frac{c_s}{v_\phi}\right)^2.
    \label{eq:beta_critical}
\end{equation}
For approximately Keplerian rotational motion, $v_\phi\sim v_{\rm K}$, and vertical hydrostatic equilibrium gives $c_s/v_{\rm K}\sim H/r$. The critical plasma $\beta$ therefore becomes
\begin{equation}
    \beta_{\rm crit}
    \sim
    \frac{2}{\Gamma}\left(\frac{H}{r}\right)^2.
    \label{eq:beta_critical_hr}
\end{equation}
For $H/r\sim0.1 - 0.3$, as found in our previous work \citep{Singh+26}, and adopting $\Gamma=14/9$, we obtain $\beta_{\rm crit}\sim10^{-2} - 10^{-1}$. Thus, for a geometrically thin accretion flow, magnetic pressure must substantially exceed gas pressure before magnetic tension becomes comparable to the inertial force associated with orbital motion.

As is seen in Figure \ref{fig:plasma_beta}, at low accretion rates, the plasma $\beta$ in the inner most regions is not much
smaller than unity, consistent with the inability of the magnetic field to interfere with the gas motion. On the other hand,
the innermost regions of disks characterized by higher accretion rates, e.g., $\dot{M} > 10^{-5} \dot{M}_{\rm Edd}$, reach plasma-$\beta$ values of order $10^{-2}$, consistent with the above order-of-magnitude estimate obtained from our analytical calculation. We conclude that at high accretion rates, magnetic tension becomes dynamically important, slowing the azimuthal gas motion, which, in turn reduces the efficiency of jet production, as is seen in Figure \ref{fig:jet_efficiency}.

\section{Discussion}
\label{sec:discussion}

\subsection{Cooling, magnetic energy transport, and spin dependence}

The principal result of this work is that increasing the mass accretion rate, and hence the importance of radiative losses in our adopted scaling, can strongly suppress the net outward energy flux carried by the jet in MADs. This is consistent with the recent results of \citet{Jacquemin2026}. The suppression depends on BH spin. It is negligible in the non-spinning models, where the efficiency is already close to zero, but is substantial for both rotating configurations. In particular, the $a_*=+0.94$ model evolves from an efficiency of approximately $120\%$ in the non-radiative limit to about $100\%$ at $10^{-7}\dot{M}_{\rm Edd}$, then to about $40\%$ at $10^{-6}\dot{M}_{\rm Edd}$, and finally to a value close to zero at $10^{-4}\dot{M}_{\rm Edd}$. The retrograde model also declines from an efficiency of approximately $20\%$ at low accretion rate to a negligible value at the highest rate considered. Thus, a large BH spin does not, by itself, guarantee a powerful outflow in a radiatively cooled MAD.

The decomposition of radial energy flux ($T^r{}_t$) indicates that this decline is associated with a net magnetic contribution rather than with a comparable reduction in the gas enthalpy flux. In the polar funnel of the prograde model, the magnetic bulk and magnetic tension terms have a substantial residual at low accretion rate. As the accretion rate increases, the two terms increasingly cancel, leaving a much smaller  electromagnetic energy flux. The retrograde models show the same qualitative tendency.
This distinction is important: the magnetic field does not have to disappear for the electromagnetic energy flux to weaken. The relevant quantity is the sum of the magnetic bulk and tension terms, not either term considered separately.

This behavior complements the usual Blandford--Znajek scaling, $P_{\rm BZ}\propto\Phi_{\rm BH}^2\Omega_{\rm H}^2$ \citep{BZ+77,Tchekho+11}. At fixed spin, the horizon angular velocity is unchanged as the accretion rate varies. The reduction in the energy flux found here therefore points to changes in the magnetic-field/plasma configuration and in the transport of electromagnetic energy through the inner flow, rather than to a change in the spin-dependent factor itself. Our results do not imply that the BH loses its rotational energy reservoir, nor do they invalidate the BZ mechanism. Instead, they show that the ability of the accretion flow to establish and maintain an outward electromagnetic energy flux can depend strongly on its thermodynamic and dynamical state.

The azimuthal-velocity profiles provide a complementary view of this change. The non-spinning models show only modest changes near the BH, whereas the rotating models display a more pronounced response. In the prograde case, the inner velocity profile changes from increasing towards smaller radii at low accretion rate to developing a maximum followed by a decline at higher rates. In the retrograde case, the radial location of the sign reversal and of the velocity maximum responds non-monotonically to the accretion rate. These different profiles show that cooling does not simply rescale the rotation of every flow by the same factor; it changes the radial distribution of rotational motion in a spin-dependent way. The coincidence between the reduced inner rotational motion and the increasing cancellation of the magnetic energy-flux terms supports a connection between the two effects.

The analytical limit developed in Section~\ref{sec:analytical_proof} makes this connection explicit. If the meridional components are negligible, the azimuthal components of the fluid motion and magnetic field are sufficiently small, and the remaining vectors lie in the $(t,r)$ subspace, the magnetic bulk and tension terms cancel exactly. The result is a vanishing radial electromagnetic energy flux despite a finite magnetic-field strength. The proof is a statement about this limiting configuration; it does not by itself establish that every condition is fully realized in the simulations. In particular, the relative strength of the toroidal and radial magnetic-field components must be checked directly before the limiting relation is interpreted as a complete description of the simulated flow.

\subsection{Implications for X-ray binaries and rapidly spinning BHs}

BH X-ray binaries provide an important observational motivation for studying the connection between accretion-flow thermodynamics and jet production. In the hard state, these systems commonly exhibit steady compact jets, whereas the compact radio emission is strongly suppressed in the soft state. During hard-to-soft transitions, the steady outflow can also evolve rapidly and be accompanied by discrete relativistic ejecta \citep{Fender2004}. Multiwavelength observations of MAXI~J1535$-$571, for example, documented rapid changes in the compact-jet spectrum as the source evolved through intermediate states \citep{Russel+20}. These observations establish that jet properties are closely linked to the changing accretion state, although they do not uniquely identify the mechanism responsible for jet suppression.

The comparison with X-ray binaries must, however, remain qualitative. The dimensionless mass accretion rates explored here extend only to $10^{-4}\dot{M}_{\rm Edd}$, well below the few-per-cent-of-Eddington luminosities commonly associated with the hard state and its transition to softer states in transient X-ray binaries. The conversion between mass accretion rate and luminosity is model-dependent, so these quantities should not be identified directly. Moreover, our simulations do not follow a complete state transition, calculate the emergent X-ray spectrum, or model the launching of discrete transient ejecta. We therefore do not claim that the present calculations reproduce the observed hard-to-soft transition or determine its transition luminosity. Rather, they isolate a mechanism by which increased radiative losses can weaken the steady electromagnetic outflow. Whether this mechanism operates with comparable strength at the higher accretion rates and in the different geometries relevant to X-ray-binary soft states requires dedicated simulations.

The implications also extend to other accreting BH systems. Our simulations reveal two concurrent changes as the accretion rate increases: a reduction in the net magnetic contribution to the radial energy flux and a modification of the azimuthal motion in the inner accretion flow. Our simulations suggest one possible contribution to this coupling: radiative cooling can lead to a reduced rotational support and alter the magnetic-field strength and the configuration of the inner flow, thereby reducing the net electromagnetic energy flux even when the BH spin is large. In this sense, the results offer a potential route to suppressing a steady, spin-powered component of the outflow without requiring the BH spin to change. This is relevant to the general problem of why a rapidly rotating BH need not always produce a powerful observable jet. The amount of spin energy available is only one ingredient; the magnetic flux and the dynamical coupling between the field and the accreting plasma also matter.

The second implications to the accreting BH systems is  that, our results caution against interpreting a large BH spin as a sufficient condition for high jet power, or using jet power as a direct proxy for spin without accounting for the accretion-flow state and magnetic configuration. A rapidly spinning BH accreting at a rate where cooling substantially changes the inner flow may have a much lower electromagnetic outflow efficiency than an otherwise comparable radiatively inefficient system. This possibility is relevant when interpreting differences in jet activity among AGN and low-luminosity accretion systems, although applying the present results to any specific source requires accounting for its accretion rate, magnetic-flux supply, and radiative regime.

\subsection{Caveats and future work}

Our work has a few limitations that should be kept in mind when interpreting these results. First, the cooling prescription is local and optically thin; the simulations do not evolve radiation transport, synchrotron self-absorption, or inverse-Compton scattering. The electron temperature is prescribed through a fixed proton-to-electron temperature ratio rather than obtained from a separate electron-energy equation \citep{Ressler+17}. The detailed response may therefore change when radiative transfer \citep{Mckinney2014,sadowski+17, curd+23, Liska+24, Chael+25} and a more complete treatment of electron heating are included such as \citet{Kawazura+19,Rowan+19}. Second, the simulations cover three spin values and use a single-loop initial magnetic configuration.
A broader exploration of spin and magnetic-flux supply will be needed to establish how general the trends reported here are.

Third, the efficiency in this work is evaluated from the energy and mass fluxes integrated over a complete spherical surface at $5r_g$. We retain the term $\eta_{\rm jet}$ to remain consistent with our previous work, but this full-surface diagnostic is a net energy-flux efficiency and is not, by itself, a decomposition into a narrowly collimated jet and a disk wind. The polar-angle decomposition helps identify the funnel contribution, but a separate angularly restricted efficiency would be needed to quantify the jet and wind powers independently that will be explored in future works. In addition, a small net electromagnetic flux through $5r_g$ does not prove that the electromagnetic extraction rate at the horizon is exactly zero; it establishes that little net electromagnetic energy is carried outward through the diagnostic surface in the high-accretion-rate models.

Future work should therefore test the limiting assumptions directly by following the radial and toroidal magnetic-field components, the meridional velocity, and the azimuthal motion in the same regions where the magnetic bulk and tension cancellation is measured. It will also be important to separate the funnel and wind contributions, extend the spin and magnetic-flux parameter space, and include more complete radiation and electron-thermodynamic treatments. These steps will determine whether the suppression mechanism identified here is robust and under what conditions it can account for the reduced jet activity observed in accreting BH systems.

\section{Conclusions}
\label{sec:conclusions}

We have investigated how radiative cooling changes the efficiency of energy outflows from MADs around BHs with different spins. Using three-dimensional GRMHD simulations spanning $a_*=-0.94$, $0$, and $+0.94$ and mass accretion rates from $10^{-7}$ to $10^{-4}\dot{M}_{\rm Edd}$, we find that increasing the accretion rate can strongly suppress the net outward electromagnetic energy flux. The response is spin-dependent, and even the rapidly rotating prograde model approaches a negligible efficiency at the highest accretion rate considered. The main conclusions are as follows:

\begin{enumerate}
    \item The jet efficiency decreases with increasing accretion rate for both rotating BH configurations. The retrograde model declines from approximately $20\%$ at low accretion rate to nearly zero at $10^{-4}\dot{M}_{\rm Edd}$. The prograde model is more efficient in the non-radiative limit, reaching approximately $120\%$, but decreases to approximately $100\%$ at $10^{-7}\dot{M}_{\rm Edd}$, to approximately $40\%$ at higher accretion rate, and approaches zero at the upper end of the explored range. The non-spinning model has a negligible efficiency throughout.

    \item Decomposing the radial stress-energy flux shows that the reduction in efficiency is associated with the net magnetic contribution, $b^2u^ru_t-b^rb_t$. The magnetic bulk and tension terms become increasingly balanced as the accretion rate increases, particularly in the polar funnel of the prograde models. Their near cancellation leaves little net electromagnetic energy flux even though the magnetic field remains present.

    \item The azimuthal motion of the inner flow changes systematically with accretion rate, but the response depends on spin. At higher accretion rates, the prograde azimuthal-velocity profiles develop a radial maximum followed by a decline towards the BH, while the retrograde models show a non-monotonic shift in the radius at which the azimuthal motion changes sign. The non-spinning models show comparatively small changes near the BH.

    \item In the limiting case where meridional and azimuthal components are negligible and the magnetic field is predominantly radial, the magnetic bulk and tension contributions cancel exactly. This provides an analytical limiting explanation for how the outward electromagnetic energy flux can become small without the magnetic field itself disappearing.
\end{enumerate}

These results show that BH spin alone is not sufficient to determine the power of an outflow from a MAD. The thermodynamic state and the resulting rotational and magnetic structure of the inner accretion flow also regulate the transport of electromagnetic energy. Radiative cooling can therefore substantially weaken the outflow from a rapidly rotating BH, providing a possible physical contribution to jet suppression in accreting BH systems. Establishing a quantitative connection with X-ray-binary state transitions will require simulations that extend to the relevant accretion rates and include a more complete treatment of radiation and the separation of jet and wind power.

\section{acknowledgement}
\begin{acknowledgments}
The numerical calculations were performed on the NVIDIA Israel-1 supercomputer using computing time generously allocated by NVIDIA. The system, which includes NVIDIA H100 GPUs and NVIDIA Spectrum-X infrastructure (NVIDIA Spectrum-4 switches and NVIDIA BlueField-3 SuperNICs), provided an approximately fourfold performance improvement compared with the Bar-Ilan University node equipped with four A100 GPUs.
\end{acknowledgments}

\bibliography{references}{}
\bibliographystyle{aasjournal}
\end{document}